\documentclass[fleqn,usenatbib]{mnras}
\usepackage{newtxtext,newtxmath}
\usepackage[T1]{fontenc}
\usepackage{stfloats}
\usepackage{rotating}
\usepackage[utf8]{inputenc} 
\usepackage[english]{babel}     % for proper word breaking at line ends
\usepackage{booktabs,caption}
\usepackage{graphicx}        
\usepackage{enumitem}           % for control of 'enumerate' numbering
\usepackage{listings}           % for control of 'itemize' spacing
\usepackage{todonotes}          % for clear TODO notes
\usepackage{longtable}
\usepackage{setspace}
\usepackage{relsize}
\usepackage{placeins}
\usepackage{pdflscape}
\usepackage{float}
\usepackage[export]{adjustbox}
\usepackage{amsfonts}
\usepackage{multicol}
\usepackage{blindtext}
\usepackage{booktabs,caption}

\DeclareRobustCommand{\VAN}[3]{#2}
\let\VANthebibliography\thebibliography
\def\thebibliography{\DeclareRobustCommand{\VAN}[3]{##3}\VANthebibliography}

\usepackage{graphicx}	% Including figure files
\usepackage{amsmath}
\usepackage{xspace}	% Advanced maths commands

\newcommand{\hi}{{\sc H\,i}\xspace}
\title[RPS in Abell~3408]{An extended 190~kpc \hi tail consistent with ram-pressure stripping revealed with MeerKAT and eROSITA observations of Abell 3408}

\author[Ndaliso et al.]{
Xola E. Ndaliso,$^{1}$\thanks{E-mail: xola.ndaliso@gmail.com}
Roger P. Deane,$^{2, 3, 1}$ John P. Hughes,$^{4}$  Ed Elson,$^{5}$ Tariq Blecher$^{6, 7}$
\\
$^1$ Wits Centre for Astrophysics, School of Physics, University of the Witwatersrand, 1 Jan Smuts Avenue, Johannesburg, South Africa\\
$^2$ Department of Physics, University of Pretoria, Hatfield, Pretoria, 0028, South Africa\\
$^3$Inter-University Institute for Data Intensive Astronomy, Department of Astronomy, University of Cape Town, Cape Town, South Africa\\
$^4$ Department of Physics and Astronomy, Rutgers, The State University of New Jersey, Piscataway, NJ, USA 08854-8019\\
$^5$ Department of Physics and Astronomy, University of the Western Cape, Robert Sobukwe Rd, 7535 Bellville, Cape Town, South Africa\\
$^6$ South African Radio Astronomy Observatory, 2 Fir Street, Black River Park, Observatory, Cape Town, 7925, South Africa\\
$^7$ Centre for Radio Astronomy Techniques and Technologies, Department of Physics \& Electronics, Rhodes University, PO Box 94, Makhanda, 6140, South Africa\\
}

\date{Accepted 2026 December 04. Received 2026 December 03; in original form 2026 September 08}

\pubyear{2015}

\begin{document}
\label{firstpage}
\pagerange{\pageref{firstpage}--\pageref{lastpage}}
\maketitle

\begin{abstract}

\noindent Galaxy clusters are laboratories for studying the interplay between the hot intra-cluster medium and the galaxies embedded within it, offering key insights into the environmental processes driving galaxy evolution. We use X-ray and \hi spectral line observations of the \textit{z}~$\sim$~0.042 Abell 3408 galaxy cluster to investigate the influence of the hot X-ray emitting intra-cluster medium on individual cluster members. {The X-ray data were obtained with \textit{eROSITA} during the performance-verification phase, while the \hi spectral-line data for 64 galaxies were obtained with MeerKAT}. Through detailed imaging and surface brightness analysis, we identify two distinct X-ray emission clumps located in the south-east direction of the cluster, both within the virial radius. Three \hi galaxies detected with MeerKAT are found in close proximity of one of these X-ray clumps. Notably, one of the galaxies shows a disturbed \hi morphology, including an extended $\sim$ 190 kpc \hi tail. {We find that the same galaxy is consistent with being ram-pressure stripped}. This galaxy also has a prominent X-ray counterpart. Taken together, the asymmetric cluster-scale X-ray emission and its spatial association with \hi-disturbed cluster members {demonstrates} the immense value of combining resolved \hi and X-ray observations. Such joint analyses directly connect the dynamical state of the intra-cluster medium to gas removal in individual galaxies. {Ultimately, this framework provides a powerful means of investigating how cluster assembly and merger-driven disturbances shape the intra-cluster medium, modulate ram-pressure stripping, and, more broadly, influence the environmental evolution of galaxies.}
\end{abstract}


%%%%%%%%%%%%%%%%%%%%%%%%%%%%%%%%%%%%%%%%%%%%%%%%%%

%%%%%%%%%%%%%%%%% BODY OF PAPER %%%%%%%%%%%%%%%%%%

\section{Introduction}

Clusters of galaxies form hierarchically, through a sequence of cosmic structure formation in which smaller groups of galaxies merge to create larger (e.g.,  $\sim$ 10~-~100~Mpc$^3$) and richer systems containing $\sim$ 50~-~1000 galaxies (see, e.g., \citealt{Mantz_2010}; \citealt{White_2010}; \citealt{Wei_2016};  \citealt{Caminha_2022}). Studying these massive 
%($\sim$10$^{15}$ M$_{\odot}$)  
($\sim$ 10$^{14}$ -- 10$^{15}$ M$_{\odot}$) and dense systems, along with their interactions, provides valuable insights into the evolution of the large-scale structure of the Universe. Likewise, on galactic scales, clusters have become a cornerstone for understanding the evolution of galaxies within
%these 
dense environments.\\

\noindent {The pioneering work of \cite{Dressler_1980}  revealed that galaxies residing in dense environments have followed an evolutionary path distinct from their counterparts in the field}. Since then, numerous studies have investigated the impact of the harsh cluster environment on galaxies within these systems. A well-established distinction is that spiral galaxies within clusters possess lower atomic and molecular gas fractions than their isolated field counterparts  (e.g., \citealt{Haynes_1984}; \citealt{Catinella_2013}; \citealt{Boselli_2014}; \citealt{Brown_2021}; \citealt{Zabel_2022}). {This depletion, particularly of the molecular gas that directly fuels star formation, suppresses star formation in cluster spirals (e.g., \citealt{Balogh_2000}; \citealt{Bigiel_2008}; \citealt{Boselli_2014}; \citealt{Broderick_2025}; \citealt{Bianchetti_2025}; \citealt{Ignesti_2026})}.\\

\noindent Galaxies typically enter clusters on predominantly radial orbits, meaning that their motion is directed mainly towards or away from the cluster centre rather than around it on approximately circular paths (see, e.g., \citealt{Biviano_2013}; \citealt{Munari_2014}; \citealt{Mamon_2019}). As they move through the cluster environment, they become susceptible to various astrophysical processes associated with the hot ($T \sim 10^7$~-~$10^8$~K), diffuse, ionized intra-cluster medium (ICM; \citealt{Gunn_Gott_1972}). Although highly diffuse, the ICM can reach typical particle number densities of $n_{\rm ICM}~\sim~10^{-3}$~cm$^{-3}$ in cluster cores. Its thermal emission is primarily observed through bremsstrahlung radiation in the X-ray band. The processes that perturb a galaxy's gas content and, in turn, its star formation can be broadly classified into two categories. The first includes gravitationally induced perturbations, such as interactions between galaxies or with the cluster's gravitational potential well (e.g., galaxy harassment; \citealt{Moore_1966}). The second involves hydrodynamic processes caused by galaxies moving through the ICM at high relative velocities ($\sim$~500~-~1000 km\,s$^{-1}$). These processes can lead to the thermal evaporation of a galaxy's interstellar medium (ISM; e.g., \citealt{Cowie_1977}) or its removal through ram-pressure stripping, whereby the pressure exerted by the ICM removes gas from the galaxy.\\

\noindent The key distinction between the two classes of cluster processes affecting galaxies is that the former influences all major galactic components (dark matter, dust, gas, and stars), whereas the latter primarily impacts only the diffuse interstellar medium \citep{Boselli_2006}. Ram-pressure stripping, first proposed $\sim$~5 decades ago as an explanation for the peculiar morphology of head-tail galaxies (e.g., \citealt{Gunn_Gott_1972}), has since been extensively studied, particularly in the nearby Universe ($z \approx 0$) and is now considered as the dominant mechanism driving morphological disturbances in galaxies within clusters and groups (e.g., \citealt{Vollmer_2001}; \citealt{Lee_2016}; \citealt{Hess_2022}; \citealt{Namumba_2026}). To highlight a few examples, \cite{Boselli_2023} discovered a $\sim$~10~kpc \hi tail associated with the dwarf irregular galaxy NGC~4523 in the Virgo Cluster. More recently, \cite{Serra_2024} found evidence of ram-pressure stripping in the Fornax Cluster galaxy NGC~1427A, revealing an \hi tail extending $\sim$~70 kpc, a result that sheds new light on the long-debated nature of this galaxy's interactions. Similarly, \cite{Roberts_2024} reported the largest known ram-pressure stripped radio continuum tail ($\sim$~100 kpc) using multi-frequency observations of the galaxy group NGC~2276.\\

\noindent Recently, there has been a surge in studies of ram-pressure-stripped galaxies in clusters at low redshift, driven by the unprecedented sensitivity of MeerKAT (\citealt{Jonas2016TheMR}), which enables detailed mapping of the \hi content of individual cluster galaxies in these relatively nearby systems. The ability of new, highly sensitive radio interferometers to map the gas content of cluster galaxies with high spatial resolution is dramatically increasing the number of galaxy clusters studied beyond the local Universe. For example, the MeerKAT International GigaHertz Tiered Extragalactic Exploration survey (MIGHTEE-\hi; \citealt{Maddox_2021}; \citealt{Lyla_2026}) is mapping the \hi content of galaxies out to \textit{z}~$\lesssim$~0.4, with early results covering the range $0.006~\lesssim~z~\lesssim~0.081$ (\citealt{Ponomareva_2021}). Similarly, the MeerKAT Galaxy Cluster Legacy Survey (MGCLS; \citealt{Knowles_2022}) comprises observations of more than 100 galaxy clusters in the \textit{L}-band. These new datasets are already yielding valuable insights into the impact of the dense cluster environment on galaxy properties. A striking example is ESO~137-001, for which \citet{Ramatsoku_2025} used MeerKAT to detect \hi in the disc and extraplanar regions for the first time. Their observations revealed an extremely \hi-deficient system with a $\sim$~40~kpc \hi tail coincident with emission detected at other wavelengths and a strongly truncated \hi disc, consistent with advanced ram-pressure stripping.\\

\noindent \cite{Merluzzi_2024} showed that ram-pressure stripping is the dominant mechanism driving the formation of radio tails in galaxies belonging to four \textit{z}~$\sim$~0.05 clusters in the Shapley Supercluster \citep{Shapley_1930}. In the dynamically active region of Abell~3558 and SC1329-313, {\cite{Gwebushe_2026} found a predominance of transition galaxies, many of which retain detectable \hi reservoirs while showing suppressed star formation and correspondingly long gas-depletion timescales}. {Their results are consistent with starvation, strangulation or weak ram-pressure stripping, rather than establishing a single dominant quenching mechanism.} Together, these studies show that different environmental mechanisms can affect both the \hi content and star formation of galaxies in dense environments. The presence of detectable \hi therefore does not necessarily exclude environmental quenching; the amount and morphology of the gas must be considered alongside the galaxy's star-formation properties and the surrounding ICM. Motivated by this, we combine MeerKAT \hi and \textit{eROSITA} X-ray observations to investigate the relationship between the ICM and the gas properties of galaxies in Abell~3408 (\textit{z}~=~0.0420). Its neighbouring cluster, Abell~3407 (\textit{z}~=~0.0428), lies nearby in projection and makes this potentially interacting cluster environment particularly relevant for studying the influence of large-scale cluster dynamics on galaxy evolution \citep{Struble_1999}.\\

\iffalse
\begin{itemize}[leftmargin=1cm]
    \item Zoom in on smaller scale. 
    \item e.g. Even more, on smaller galactic scales studying of galaxy clusters has revealed various processes that affect individual cluster galaxies.
    \item Zoom in gradually into the various processes - mention a few and then focus on ram-pressure stripping
    \item Link it to X-ray and \hi studies e.g. the Fornax MeerKAT papers, and the X-ray. 
    \item wrap off with A4308 e.g. Bright, low-redshift, potentially interacting groups and clusters
such as A3408 (z = 0.0420, Struble $\&$ Rood 1999) and A3407
(z = 0.0428, Struble $\&$ Rood 1999) provide the opportunity to
widen this knowledge.
\end{itemize}
\fi

\noindent In this paper, we study the impact of the hot X-ray emitting intra-cluster medium (ICM) of the Abell~3408 {galaxy cluster} on cluster galaxies. We use X-ray observations from \textit{eROSITA} \citep{Boller_2021} and \hi spectral line data of 64 galaxies within this cluster, observed with MeerKAT. This paper is structured as follows: Section~\ref{sec:observations} presents calibration and imaging for the MeerKAT data and the processing of the X-ray observations and data products. In Section~\ref{sec:surf_brightness} we present the surface brightness extraction, and analysis of the \hi galaxies with X-ray counterparts. Our spectral analysis and fitting approach are presented in Section~\ref{sec:spec_analysis}. We carry out a ram-pressure stripping analysis for the two galaxies near an X-ray clump that have available stellar-mass estimates in Section~\ref{sec:ram_pressure} and present conclusions and summary in Section~\ref{sec:conclusions}. Throughout this work, we assume a flat base-$\Lambda$CDM cosmology with $\Omega_{\rm M}$~=~0.315, $\Omega_{\rm \Lambda}$~=~0.685, and \textit{H}$_{\rm 0}$~=~67.4~km\,s$^{-1}$\,Mpc$^{-1}$ (\citealt{Planck_2018}). At the redshift of Abell~3408, the luminosity distance is 192.7~Mpc and the angular-diameter distance is 177.5~Mpc, such that 1~arcsec corresponds to 0.861~kpc.

\section{Observations and Data processing}
\label{sec:observations}

\subsection{MeerKAT}
\label{subsec:meerkat} 

The Abell 3408 galaxy cluster was observed with MeerKAT on 11, 12 of May 2019 with 61 antennas. The data were taken using the \textit{L}-band receivers (900~-~1670~MHz), with a bandwidth of 856~MHz divided into 4096 channels (see Table 1 of \citealt{Ndaliso_2025}). The 209~kHz channel width has an equivalent velocity width of $\sim$ 46~km\,s$^{\rm -1}$ at \textit{z} $\sim$ 0.042. The full observation duration was $\sim$~11.6~hours with integration time set to eight seconds. J0408-6545 was used as a primary flux and bandpass calibrator and was observed for 10~minutes after every 2-hour scan of the target. The gain calibrator, J0825-5010 was observed for 2~minutes after every 1~minute scan of the target. \\

\subsubsection{Calibration and Imaging}

A 100~MHz subset (1300~-~1400~MHz) of the MeerKAT data, covering all the \hi cluster members, was processed. Radio frequency interference (RFI) was flagged with \textsc{AOFlagger} \citep{Offringa_2010}, and calibration was performed with an early version of \textsc{oxkat} \citep{Heywood_2020}, solving in order for geometric delays, initial gain phases, bandpass, complex gains, and absolute flux scaling. Self-calibration involved iterative imaging with a Briggs robust parameter of $-$0.3 and phase-only self-calibration every 20 seconds, achieving $\sim$~10 per cent flagging in XX and YY polarizations due to the relatively clean \textit{L}-band region. Continuum emission was imaged and modelled using \textsc{wsclean} \citep{Offringa_2010} to create a multi-frequency synthesis (MFS) image with four 25 MHz sub-bands.\\

\noindent Deconvolution used a multi-stage approach: an initial MFS image with auto-masking at 10$\sigma_{\rm global}$, a static mask derived with \textsc{ddfacet} \citep{Tasse_2018} at 6$\sigma_{\rm local}$ \citep{Heywood_2020} to avoid bright source artifacts, and a final MFS image with both static and auto-masking. The process successfully deconvolved sources of varying brightness. Continuum emission was subtracted by removing a frequency-linear visibility model from calibrated visibilities, followed by generating a clean cube with \textsc{wsclean} at a 5$\sigma_{\rm global}$ auto-masking threshold. Residual continuum was mitigated via image-plane subtraction using a first-order polynomial fit per pixel with \textsc{casa}'s \textsc{imcontsub} task, reducing artifacts to thermal noise levels. The final cube achieved a 209~kHz channel noise of 85 $\mu$Jy\,beam$^{-1}$ with Briggs robust weighting of 0.5. Primary beam correction was applied using a MeerKAT Stokes I beam model generated by the \textsc{eidos} package \citep{Asad_2021}, matching the data cube's frequency and angular dimensions. The cube was primary-beam corrected by dividing pixel intensities by the beam model. The PSF FWHM is 13.1~$\times$~ 11.7 arcseconds with a position angle of $\sim$ 42.6$^\circ$ East of North.

\subsubsection{Source finding}

{The Source Finding Application (\textsc{SoFiA}, version~1; \citealt{Serra_2015}) was run on the final primary-beam-corrected cube. The procedure comprised boxcar smoothing up to 30~arcsec and 209~kHz, thresholding at $3.8\sigma$, merging detections separated by less than 18~arcsec and 90~km\,s$^{-1}$, and filtering with a statistical reliability threshold of 90~per~cent and a minimum integrated signal-to-noise ratio (S/N) of~15. The S/N cut was applied before growth-curve mask dilation and final source parameterisation. For the cluster detections, the masks were subsequently grown until the recovered flux converged. The final catalogue contains 64 detections, with integrated S/N values ranging from 14.25 to 150.75 and a median of 29.51. Two final catalogue S/N values fall below 15. These post-dilation measurements differ from the statistic used during the earlier selection stage. Individual reliability estimates are not retained in the final catalogue. No injection-and-recovery completeness assessment was performed, so the adopted reliability threshold should not be interpreted as a completeness fraction.} \\

\noindent {\citet{Ndaliso_2025} report that 19 detections span at least three independent resolution elements. Excluding fitted inclinations below $30^{\circ}$ left 16 converged kinematic models, of which two were excluded from further analysis after inspecting their rotation curves. These modelling requirements are more restrictive than the availability of morphological information. IDs~26, 50 and~52 have catalogue integrated S/N values of 144.4, 79.0 and~53.6, respectively; these values do not by themselves establish the significance of individual faint features. The local RMS at detected-source positions ranges from approximately 82 to 438~$\mu$Jy\,beam$^{-1}$, with a median of 108~$\mu$Jy\,beam$^{-1}$. For IDs~26, 50 and~52 it is approximately 107, 130 and 117~$\mu$Jy\,beam$^{-1}$, respectively. These measurements characterize spatially varying sensitivity at source positions, rather than full-field completeness or primary-beam variation within each galaxy.} \\

\noindent {DSS \textit{R}-band images provide an optical reference for counterpart identification and comparison with the gas distribution; stellar masses are derived from WISE photometry. Counterparts were inspected using \hi intensity-map contours overlaid on DSS and WISE W1 images. In a separate automatic optical-catalogue match, we retained the nearest entry classified as a galaxy with an available \textit{R}-band magnitude within 5~arcsec of the \hi position. This gives 40 associations out of 64 detections (62.5~per~cent), with a median separation of 2.04~arcsec and a range of 0.27~-~4.86~arcsec. The remaining 24 sources do not satisfy this catalogue criterion; this does not establish the absence of a visible optical counterpart.} \\

\noindent {WISE counterparts were selected based on their positions and infrared/optical appearance. Possible environment-driven displacements of the \hi were not used as a selection criterion. The separate manual WISE selection gives 55 counterparts and nine cases without a selected counterpart. Of the selected entries, 52 are the nearest WISE neighbour, 2 are the second nearest and 1 is the fifth nearest. Two associations affected by bright foreground-star contamination were excluded from the stellar-mass estimate analysis. The W1~-~W4 detection counts are 55, 50, 41 and~25, respectively; these are infrared band-specific counts, not DSS matching fractions. We do not classify the nine sources without a selected WISE counterpart as optically dark \hi sources, since the absence of an association may reflect faint or confused emission in the available imaging.}

\begin{figure*}
    \centering
    \includegraphics[scale=0.8]{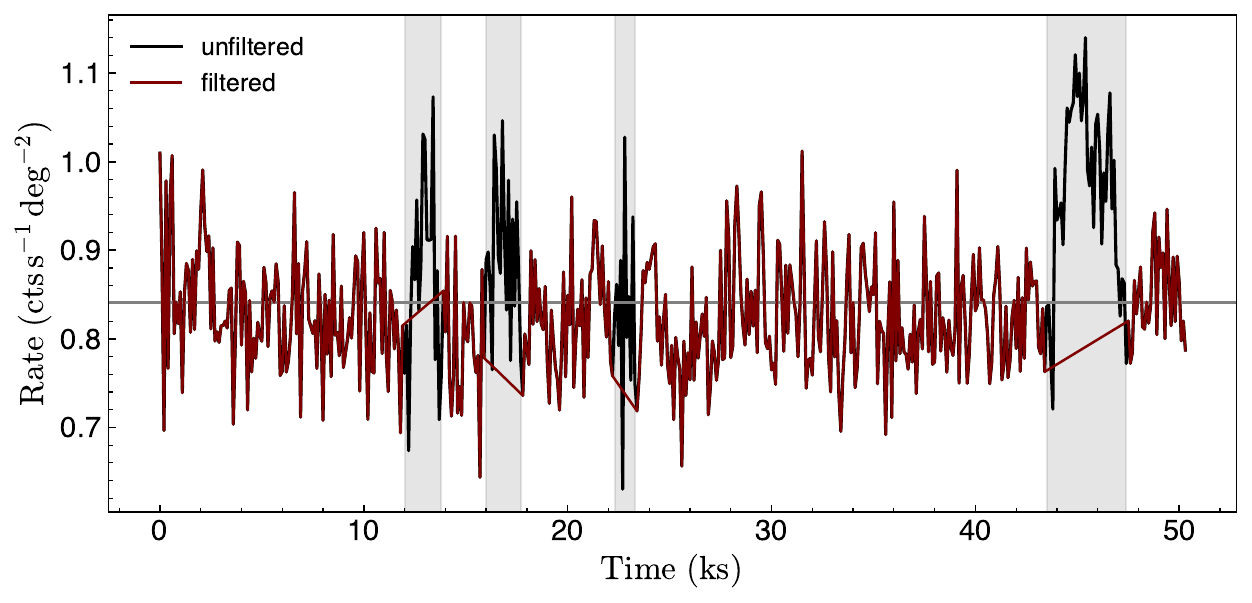}
    \caption{TM0 (combined TMs 1, 2, 5, 6 and 7) hard-band (6 - 9 keV) light curve of the processed event file. The mean of the rate is presented with the grey line.}
    \label{fig:light_curve}
\end{figure*}

\begin{figure}
    \centering
    \includegraphics[scale=0.57]{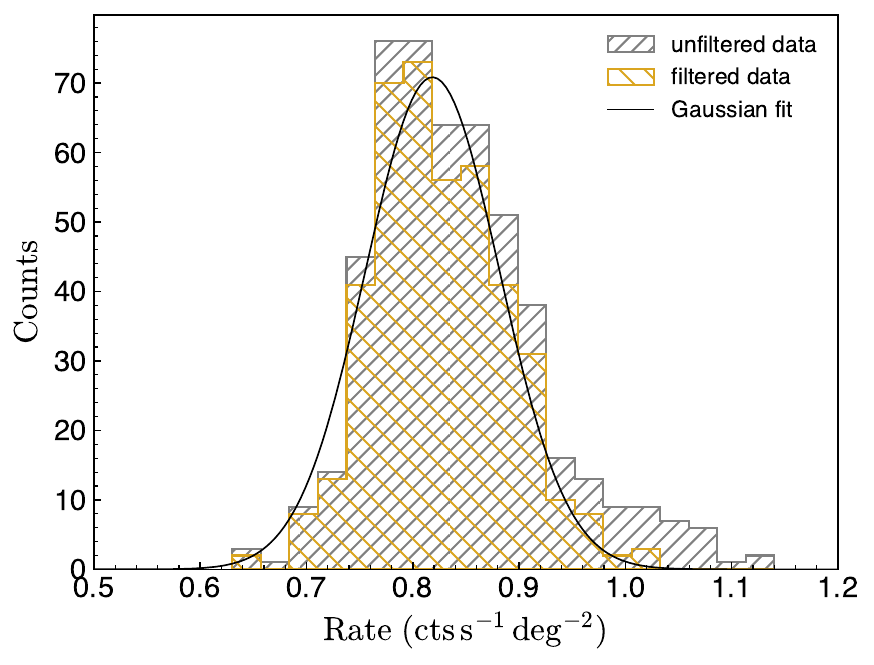}
    \caption{{Distribution of the TM0 hard-band light curve before (grey) and after (yellow) filtering to remove the four flared time intervals shown in Figure~\ref{fig:light_curve}. The Gaussian fit is performed on the filtered light curve (yellow).}}
    \label{fig:gaussian_fit}
\end{figure}

\subsection{eROSITA}
\label{subsec:eROSITA}

\textit{eROSITA} is an X-ray telescope mounted on the Spectrum-Roentgen-Gamma (SRG) space observatory, which was launched mid-2019 \citep{Sunyaev_2021}. It consists of seven identical and co-aligned X-ray mirrors housed in a common optical bench. The telescope mirrors provide an average point spread function (PSF) of around 26 arcsec half power diameter (\citealt{Predehl_2021}). The primary aim of the \textit{eROSITA} X-ray telescope is to conduct an all-sky survey (the \textit{eROSITA} All Sky Survey: eRASS) every half year.\\

\noindent The Abell~3408 galaxy cluster was observed during Performance Verification (PV) observations of the AGN 1H0707$-$495 on the 11th of October 2019 (\citealt{Boller_2021}; \citealt{Iljenkarevic_2022}), with corresponding observation ID 300003. The full, $\sim$ 60 ks, pointed PV-observation was only performed by the Telescope Modules (TM) 5, 6, and 7, while TM 1, and 2 were only activated for 16 and 10 ks respectively, towards the end of the observation, when the source was essentially static.\\ 

\subsubsection{Data processing}

In this study, we utilize data from processing configuration 001 and conduct data reduction with the latest Docker image of the \textit{eROSITA} Science Analysis Software System (eSASS; \citealt{Brunner_2018}, \citealt{Predehl_2021}).\\

\noindent We start by creating a clean event file using the \texttt{evtool} task, with the \texttt{flag} parameter set to \texttt{0xc00fff30} to exclude bad pixels and the heavily vignetted corners of the square CCDs. To incorporate all valid event patterns (single, double, triple, and quadruple), we set \texttt{pattern}~=~15. We then extract a hard-band (6~-~9~keV) light curve, shown in Figure~\ref{fig:light_curve}. The light curve is clearly dominated by several periods of enhanced background activity due to soft proton flares, which are removed using a time filter generated with the \texttt{flaregti} task. After filtering, the resulting count-rate distribution (Figure~\ref{fig:gaussian_fit}) is more symmetric and consistent with a Gaussian distribution, indicating effective removal of flaring intervals. The \texttt{flaregti} task writes a \texttt{FLAREGTI} extension to the event file, which is subsequently applied in a second run of \texttt{evtool} to select the corresponding good-time intervals (GTIs) and produce the final cleaned photon image. The filtered light curve is also shown in Figure~\ref{fig:light_curve}.

\subsubsection{Image creation}
\label{sec:image_creation}
\noindent To study the hot gas emission, we generate a combined soft-band (0.8~-~2.3 keV) image, TM0, which integrates data from all the Telescope Modules (TMs). For all the TMs the lower energy limit is set to 0.8~keV, in attempts to account for TMs without on-chip filter, and thus are susceptible to optical light leak contamination (\citealt{Predehl_2021}). \\

\noindent To produce a cleaned and exposure-corrected count rate image, we subtracted the particle-induced background (PIB) from the TM0 soft-band (0.8~-~2.3\,keV) image, which combines data from TMs 1, 2, 5, 6 and~7. For each TM, we modelled the PIB using the \textit{eROSITA} Filter-Wheel-Closed (FWC) observation data, leveraging the minimal temporal variability of the PIB spectral shape. As the count rate in the hard-band (6~-~9\,keV) is dominated by PIB events, we used the counts in this band from the observations to estimate the total PIB counts (\citealt{Reiprich_2021}; \citealt{Koribalski_2024}; \citealt{Veronica_2025}). \\

% Specifically, for each TM, we computed the hard-band counts as:

% \begin{equation}
%     N_{\text{PIB, hard}} = \sum_{\text{events}} \mathbb{1}_{\{E \in [6, 9] \, \text{keV}\}}
% \end{equation}

% \noindent where \( \mathbb{1} \) is the indicator function for events within the 6--9\,keV range. The soft-band PIB counts were then derived by multiplying the hard-band counts by the soft-to-hard band count ratio from the FWC data:

% \begin{equation}
%     R = \frac{\sum_{\text{FWC, soft}} C_{\text{FWC}}(E)}{\sum_{\text{FWC, hard}} C_{\text{FWC}}(E)}
% \end{equation}

% \begin{equation}
%     N_{\text{PIB, soft}} = N_{\text{PIB, hard}} \cdot R
% \end{equation}

% \noindent where \( C_{\text{FWC}}(E) \) represents the FWC spectral counts, with the soft band defined as 0.2-2.3\,keV for TMs with on-chip filters (TMs 1, 2, 6) and 0.8-2.3\,keV for those without (TMs 5, 7), and the hard band as 6-9\,keV. The soft-band PIB counts were spatially distributed by multiplying them by the TM0 non-vignetted exposure map, generated with the \texttt{expmap} task, normalized to unity:

% \begin{equation}
%     M_{\text{PIB}}(x, y) = N_{\text{PIB, soft}} \cdot \frac{E_{\text{non-vign}}(x, y)}{\sum_{x, y} E_{\text{non-vign}}(x, y)}
% \end{equation}

% \noindent where \( E_{\text{non-vign}}(x, y) \) is the non-vignetted exposure map for the TM0 image. The PIB-subtracted count image was obtained by subtracting the PIB map from the photon count image:

% \begin{equation}
%     I_{\text{sub}}(x, y) = I_{\text{photon}}(x, y) - M_{\text{PIB}}(x, y)
% \end{equation}

\begin{figure*}
    \centering
    \hspace*{-.65cm}\includegraphics[scale=.9]{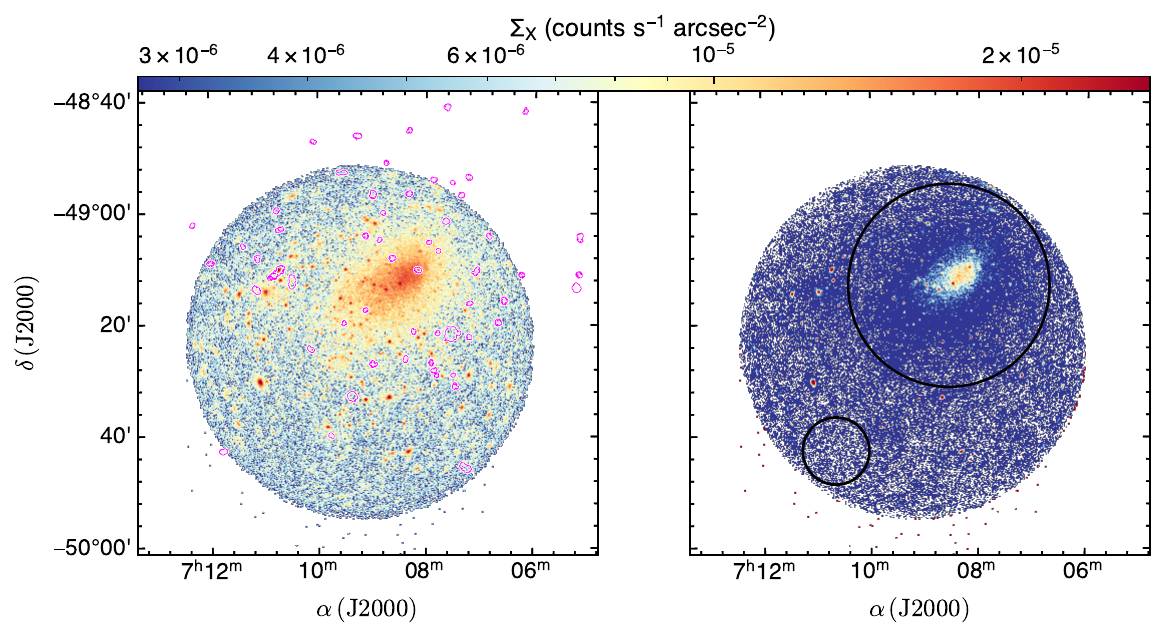}
    \caption{{\textit{Left}: Original TM0 photon-count image of Abell~3408 in the 0.8~–~2.3~keV band, with MeerKAT \hi contours overlaid in magenta. \textit{Right}: The same field after subtraction of the particle-induced background and exposure correction. The large black circle marks the source aperture used for spectral extraction, with radius 18.235 arcmin, centred at 07h08m33.107s, $-49^{\circ}13^{\prime}04.961^{\prime\prime}$. The smaller circle marks the corresponding background aperture, with radius 6.029 arcmin, centred at 07h10m39.303s, $-49^{\circ}42^{\prime}46.841^{\prime\prime}$. This background aperture lies beyond the adopted \textit{R}$_{200}$ and is distinct from the imaging CXB reference region. }}
    \label{fig:tm0_corrected}
\end{figure*}

\begin{figure}
    \centering
    \includegraphics[scale=0.31]{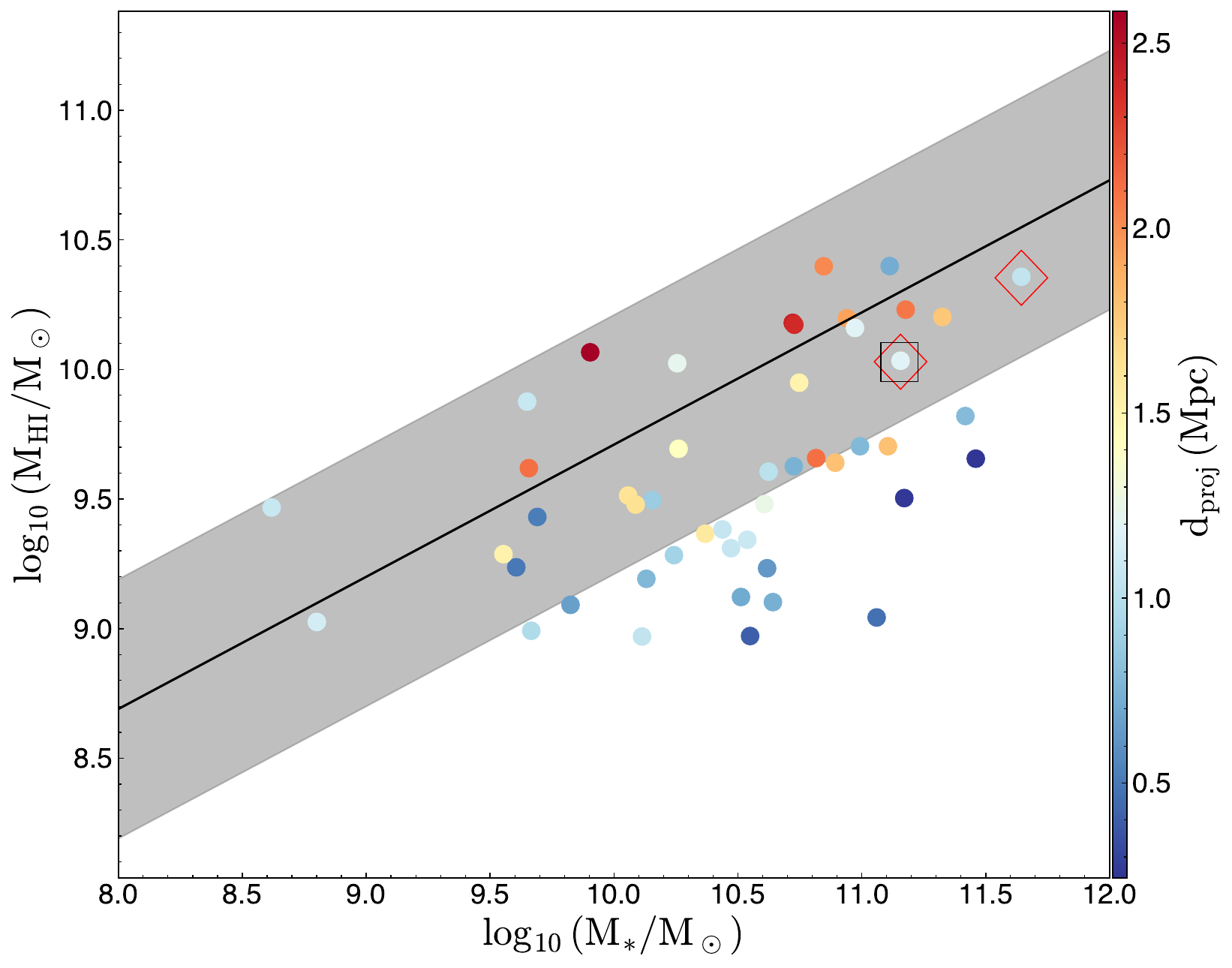}
    \caption{The \textit{M}$_{\rm HI}$ - \textit{M}$_{*}$ relation for all the Abell 3408 galaxies with calculated stellar masses. The HIPASS \textit{M}$_{\rm HI}$ - \textit{M}$_{*}$ relation \citet{Parkash_2018} is shown with the black line with 1$\sigma$ in grey. The black square shows the position of the galaxy that aligns with an X-ray counterpart, and the red diamonds mark the two galaxies near X-ray clump~1 for which stellar-mass measurements are available. The third \hi galaxy near the clump is not shown because it does not have a stellar-mass estimate and therefore cannot be placed on this relation. The points are coloured by the projected distance of the sources from the cluster centre.}
    \label{fig:hi_fraction}
\end{figure}

\begin{figure*}
    \centering
    \hspace*{-.65cm}\includegraphics[scale=.27]{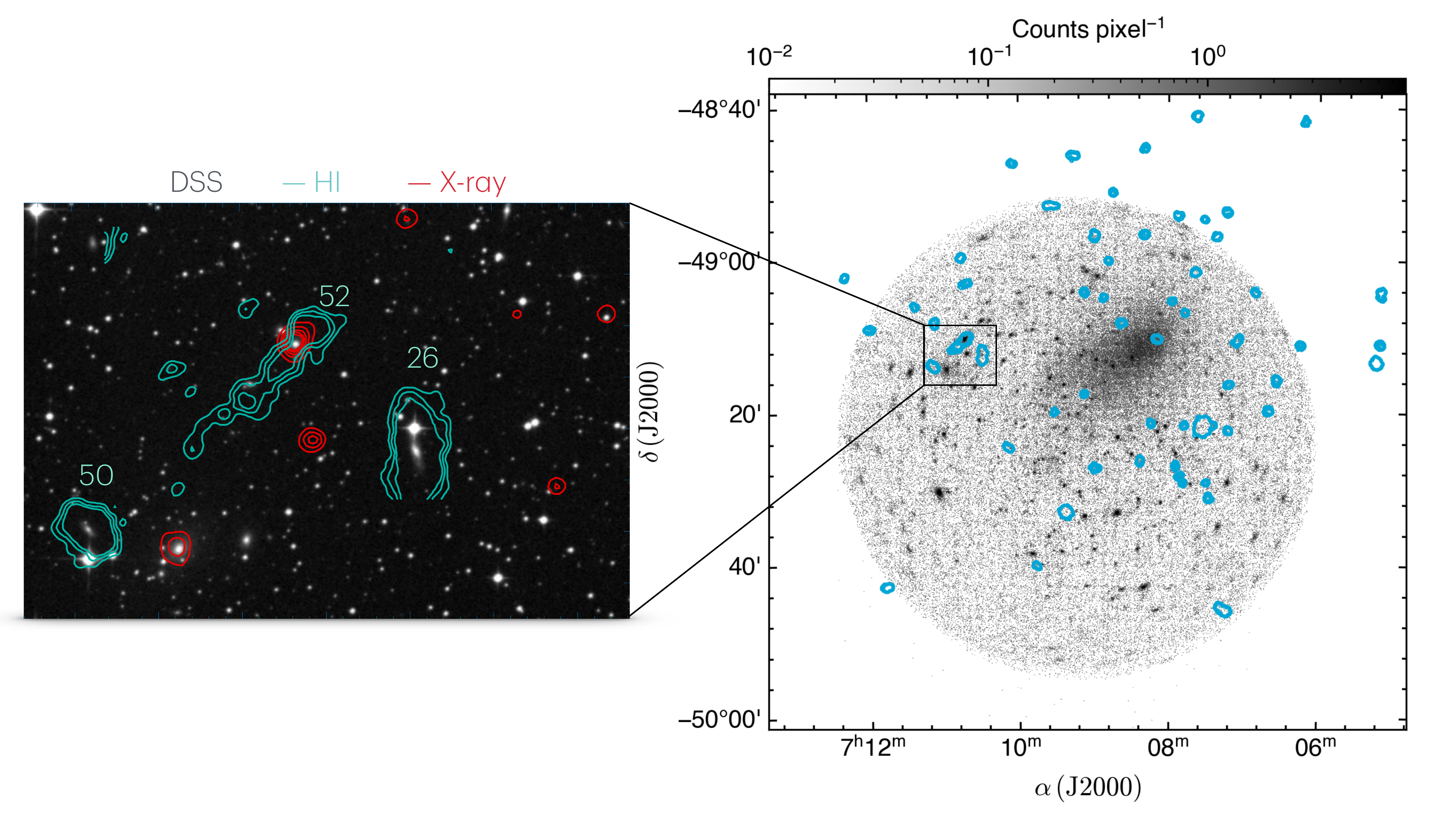}
    \caption{\textit{Right:} Full-field \textit{eROSITA} TM0 photon-count image of Abell~3408 in the 0.8~-~2.3~keV band, overlaid with MeerKAT \hi contours in cyan. {The black rectangle identifies the selected region containing IDs~26, 50 and~52 near X-ray clump~1.} \textit{Left:} Enlarged DSS image of this region, showing galaxies ID~26, ID~50, and ID~52. Cyan and red contours trace the MeerKAT \hi and \textit{eROSITA} X-ray emission, respectively. ID~52 exhibits an extended, one-sided \hi tail spatially associated with the X-ray emission.}
    \label{fig:locator}

\end{figure*}

\noindent Following the PIB subtraction from the TM0 soft-band (0.8~-~2.3\,keV) image, we correct for exposure, by dividing the PIB subtracted photon image with the non-vignetted exposure map, created using the \texttt{expmap} task of the eSASS software, setting  the \texttt{withvignetting} parameter to \texttt{no}. The TM0 soft-band image and the fully-corrected (i.e. PIB and exposure corrected) photon image are presented on Figure~\ref{fig:tm0_corrected}.

\subsubsection{X-ray source detection}

To investigate the extended X-ray emission from the intra-cluster medium, we remove bright point sources, such as Active Galactic Nuclei (AGN) and foreground/background point sources. We adopt the methodology outlined in \cite{Pacaud_2006} and \cite{Ramos-Ceja_2019}. Using the soft-band TM0 photon image, we apply a wavelet-filtering algorithm to suppress Poisson noise and enhance point-source signals (\citealt{Veronica_2022}). Point sources are then detected in the wavelet-filtered image using \texttt{SExtractor} (\citealt{Bertin_1996}). {The automatic candidates were inspected by overlaying their detection apertures on the X-ray image. Compact-source candidates were distinguished from brightness peaks and substructure within the diffuse cluster emission; candidates associated with the latter were excluded from the discrete-source masking list. The corrected catalogue contains 111 entries. We apply the adopted cheesemask to exclude discrete-source apertures from the science images. This visual refinement assesses suitability for masking rather than calibrating the completeness or false-positive rate of the initial detection run. The source mask excludes discrete-source apertures while retaining the extended emission for the surface-brightness analysis (Section~\ref{sec:surf_brightness}).}

\subsection{MeerKAT \hi galaxies}

\noindent Using the source-finding algorithm \textsc{SoFiA}, described in Section~\ref{subsec:meerkat}, we detected 64 \hi galaxies in the MeerKAT observations of Abell~3408 (Figure~\ref{fig:tm0_corrected}). For galaxies with WISE counterparts, stellar masses (\textit{M}$_{*}$) were calculated from the W1 luminosity and W1~-~W2 colour following Equation~1 of \citet{Cluver_2014}, where W1 and W2 correspond to 3.4 and 4.6~$\mu$m, respectively. The \hi masses (\textit{M}$_{\rm HI}$) were calculated from the integrated \hi line fluxes measured from the moment-0 maps.\\

\noindent {We focus below on IDs~26, 50 and~52, the three \hi detections projected near the south-eastern X-ray enhancement labelled clump~1. ID~52 is of particular interest because of its extended asymmetric \hi emission and prominent X-ray counterpart. The pressure calculation is restricted to IDs~26 and~52, for which stellar-mass estimates are available; ID~50 lacks a reliable estimate.}\\

\noindent Figure~\ref{fig:hi_fraction} presents the \textit{M}$_{\rm HI}$~-~\textit{M}$_{*}$ relation for the galaxies with available stellar-mass estimates. The solid black line shows the reference relation derived from HIPASS galaxies by \citet{Parkash_2018}, while the grey band represents the $1\sigma$ scatter about this relation. The data points are coloured according to their projected distance from the centre of Abell~3408. {Within the detected sample, galaxies at smaller projected clustercentric distances tend to lie farther below the HIPASS relation at a given stellar mass. Spatially varying sensitivity and the absence of a completeness correction mean that this tendency cannot be interpreted as an unbiased cluster-wide relation.}\\

\noindent The red diamonds identify galaxies ID~26 and ID~52, the two galaxies near X-ray clump~1 for which stellar-mass estimates are available. The third galaxy in this region, ID~50, is not included because it lacks a stellar-mass estimate. ID~52 is additionally enclosed by a black square because it has a prominent X-ray counterpart; therefore, it belongs to both highlighted categories. From the \texttt{SExtractor} source flux, we estimate an X-ray luminosity of \textit{L}$_{\rm X}=2.94\times10^{41}$~erg\,s$^{-1}$ for this galaxy. Figure~\ref{fig:locator} shows the locations of the three galaxies within
the cluster and provides an enlarged view of their \hi and X-ray emission.\\

% \begin{table}
%     \centering
%     \scriptsize % or \footnotesize
%     \setlength{\tabcolsep}{3pt} % default is 6pt
%     \caption{RA, DEC, H\,\textsc{i} mass ($M_{\rm HI}$), stellar mass ($M_{*}$), 
%     X-ray luminosity ($L_{X}$), and projected distance ($d_{\rm proj}$) for the four 
%     galaxies with X-ray counterparts.}
%     \begin{tabular*}{\linewidth}{@{\extracolsep{\fill}} cccccc}
%     \hline
%     $\rm \alpha\ (J2000)$ & $\rm \delta (J2000)$ &
%     log(\textit{M}$\rm_{HI}$) & log(\textit{M}$\rm_{*}$) & \textit{L}$\rm_{x}$ &
%     \textit{d}$\rm_{proj}$\\
%     h:m:s & d:m:s & M$_{\odot}$ & M$_{\odot}$ & 10$^{43}$ergs\,s$^{-1}$ & Mpc \\
%     \hline
%     7 10 45.10 & -49 10 40.69 & 10.03 & 11.16 & 0.029 & 1.19 \\
%     7 10 08.49 & -49 24 34.34 & 9.88  & 9.649  & 0.011 & 1.07 \\
%     7 07 32.61 & -49 21 44.91 & 10.40 & 11.112 & 0.016 & 0.71 \\
%     7 11 08.34 & -49 13 52.38 & 10.07 & ---    & 0.058 & 1.40 \\
%     \end{tabular*}
% \label{tab:lx}
% \end{table}

\section{Surface-brightness analysis}
\label{sec:surf_brightness}

In addition to the two-dimensional image analysis, we conducted a quantitative surface-brightness analysis to examine the morphology of the intra-cluster medium emission. Surface-brightness profiles centred on the cluster allow us to compare the emission in different directions and identify enhancements or depressions relative to the full azimuthal profile. We used the TM0 photon image in the 0.8~-~2.3~keV energy band, with point sources excluded using the corresponding cheesemask. The PIB map was calculated as described in Section~\ref{sec:image_creation} and was not estimated again during the profile extraction.\\

\noindent {Surface-brightness profiles were extracted to
29.5~arcmin, approximately $R_{200}$ (29.05~arcmin), using circular
annuli centred on the X-ray peak. We divided the image into four
$90^{\circ}$ sectors, with position angle measured east of north:
NE ($0$~-~$90^{\circ}$), SE ($90$~-~$180^{\circ}$),
SW ($180$~-~$270^{\circ}$), and NW ($270$~-~$360^{\circ}$).
Radial bins were combined until each full annulus contained at least
100 photon counts, including only unmasked pixels with valid exposure.
We also repeated the extraction with elliptical annuli
($q=0.56$, position angle $125^{\circ}$), using the area-equivalent
radius $R_{\rm circ}=\sqrt{ab}$. Directional differences remain visible
with both geometries, although this does not establish unchanged
statistical significance for individual enhancements.} \\

\noindent {The imaging cosmic X-ray background (CXB) was measured
within a circular region of radius 5~arcmin, centred at $\alpha = 07^{\rm h}10^{\rm m}28.8^{\rm s}$ and $\delta = -49^\circ46'26.2''$ (J2000).
For an extraction region $A$, we define the unmasked, vignetted
exposure-area as
\begin{equation}
\mathcal{E}_A=\Omega_{\rm pix}\sum_{p\in A}E_p,
\label{eq:exposure_area}
\end{equation}
where $E_p$ is the vignetted exposure of pixel $p$ and
$\Omega_{\rm pix}$ is its angular area. The exposure-area therefore
has units of $\mathrm{s\,arcsec^2}$.}

\noindent {In the background region, denoted by $b$,
$C_{{\rm phot},b}$ and $C_{{\rm PIB},b}$ are the observed photon counts and predicted PIB counts, and $\sigma_{C_{\rm PIB},b}$ is the uncertainty in the predicted
PIB counts in the background region due to the PIB normalization. We calculate
\begin{equation}
\begin{aligned}
\Sigma_{\rm CXB}
&=\frac{C_{{\rm phot},b}-C_{{\rm PIB},b}}{\mathcal{E}_b},\\
\sigma_{\rm CXB}
&=\frac{\sqrt{C_{{\rm phot},b}+
                 \sigma_{C_{\rm PIB},b}^{2}}}{\mathcal{E}_b}.
\end{aligned}
\label{eq:cxb_measurement}
\end{equation}
The region contains 1874 photon counts and a predicted PIB
contribution of $1063.27\pm5.46$ counts, giving
$\Sigma_{\rm CXB}=(3.275\pm0.176)\times10^{-7}$~
$\mathrm{counts\,s^{-1}\,arcsec^{-2}}$.
This uncertainty assumes independent photon-counting and
PIB-normalization errors and negligible cluster emission in the
reference region.} \\

\noindent {For radial bin $i$, the background-subtracted
surface brightness is
\begin{equation}
\Sigma_{{\rm X},i}
=\frac{C_{{\rm phot},i}-C_{{\rm PIB},i}}{\mathcal{E}_i}
-\Sigma_{\rm CXB},
\label{eq:subtracted_sb}
\end{equation}
where $C_{{\rm phot},i}$ and $C_{{\rm PIB},i}$ are the observed
photon counts and predicted PIB counts in that bin.}\\

\noindent {The background uncertainties are correlated between
radial bins because the same CXB estimate and PIB normalization
affect the entire profile. The PIB normalization also affects the
background region used to estimate the CXB. We account for these
shared contributions jointly in the covariance matrix used for
fitting, together with the photon-counting errors. Background
uncertainty is included once, rather than added independently to
each bin. Plotted error bars show the marginal uncertainty of each
point; the fit retains the correlations between points.} \\

\noindent {We fit the full-azimuth profile using \textsc{emcee} \citep{Foreman_Mackey_2013} and the single-$\beta$ model \citep{Cavaliere_1976},
\begin{equation}
\Sigma_{\rm model}(R)=\Sigma_0\left[1+(R/r_c)^2\right]^{-3\beta+1/2}.
\label{eq:sb_beta_model}
\end{equation}
The Gaussian log likelihood is
$-\tfrac12[\boldsymbol{d}^{\mathsf T}V^{-1}\boldsymbol{d}
+\ln\det V]$ up to a constant, where
$\boldsymbol{d}=\boldsymbol{\Sigma}_{\rm X}
-\boldsymbol{\Sigma}_{\rm model}$
is the residual vector and $V$ is the covariance matrix
including photon-counting uncertainty and the shared PIB and
CXB contributions described above. Priors are uniform in $\ln\Sigma_0$, $\ln r_c$ and $\beta$, with bounds $10^{-12}<\Sigma_0<1$ in counts\,s$^{-1}$\,arcsec$^{-2}$, $0.01<r_c<100$~arcmin and $0.3<\beta<2$. The adopted circular-profile posterior gives
\begin{equation}
\begin{aligned}
\Sigma_0&=3.778^{+0.075}_{-0.075}\times10^{-2}\,
\mathrm{counts\,s^{-1}\,arcmin^{-2}},\\
r_c&=2.712^{+0.088}_{-0.085}\ \mathrm{arcmin},\\
\beta&=0.4863^{+0.0070}_{-0.0067}.
\end{aligned}
\label{eq:beta_fit_results}
\end{equation}
These are medians and central 68~per~cent intervals conditional on the model and covariance. The measured $r_c$~-~$\beta$ posterior correlation is 0.918; joint draws are retained for the density calculation.}\\

\begin{figure*}
\centering
\hspace*{-1.5cm}\includegraphics[scale=0.43]
{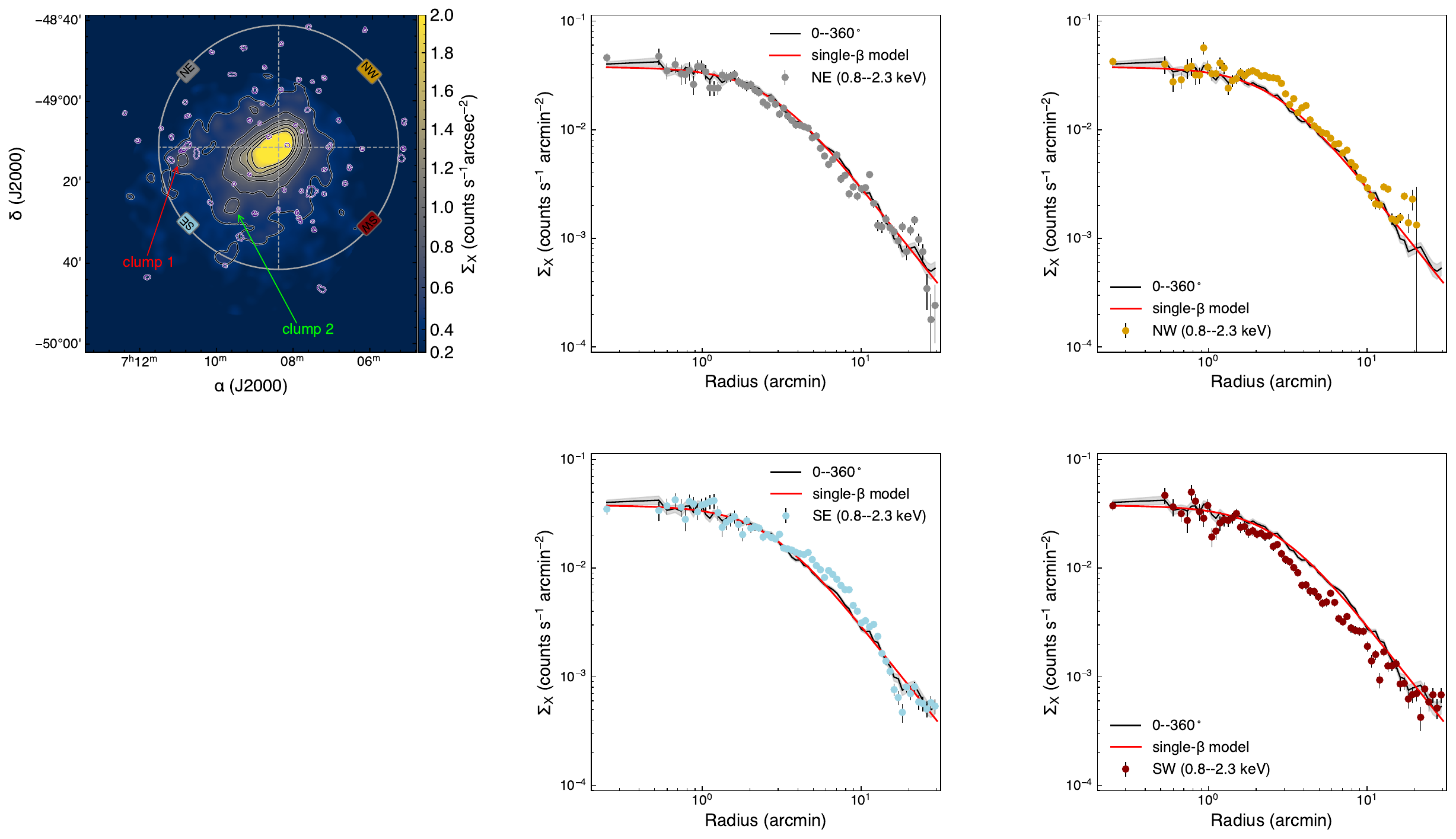}
\caption{
    \textit{Top left}: Smoothed TM0 photon image of Abell~3408 in the 0.8--2.3~keV energy band, with detected point sources excluded. The MeerKAT \hi contours are shown in indigo. The radial extraction boundary and four position-angle sectors are overlaid. Position angle is measured east of north, giving NE (\(0^{\circ}\)--\(90^{\circ}\)), SE (\(90^{\circ}\)--\(180^{\circ}\)), SW (\(180^{\circ}\)--\(270^{\circ}\)), and NW (\(270^{\circ}\)--\(360^{\circ}\)). \textit{Right}: Surface-brightness profiles in the four sectors. The coloured points show the sector profiles, while the black curve and grey uncertainty region show the full-azimuth profile. {The red curve shows the single-$\beta$ model fitted to the full-azimuth profile, accounting for the correlated background uncertainties described in the text.}}
\label{fig:surf_brightness}
\end{figure*}

\noindent {The adopted circular fit has $\chi^2=196.28$
for 64 nominal degrees of freedom ($\chi^2_{\rm red}=3.07$),
so the single-$\beta$ model does not adequately reproduce all
the structure in the surface-brightness profile. We use its
parameters to construct an approximate, spherically symmetric
ICM density profile for the ram-pressure calculation. The
resulting densities and pressures are conditional on this
smooth-profile approximation; sensitivity to profile geometry
and additional scatter is examined separately.} \\

\noindent {To assess sensitivity to departures from the
smooth profile, we repeated the circular fit allowing additional
fractional scatter about the model. The inferred scatter is
$0.067\,[0.058,0.077]$, and the uncertainties in $r_c$ and $\beta$
increase by approximately a factor of 1.6, while their median
values remain close to the adopted estimates. For the elliptical
extraction, we obtain $r_c=3.153\,[3.053,3.256]$~arcmin and
$\beta=0.5467\,[0.5375,0.5564]$, with $\chi^2=324.26$ for
64 nominal degrees of freedom. Brackets denote the
16th~-~84th percentiles. Neither extraction is adequately
described by a single-$\beta$ model. The effects of these
alternative fits on the inferred densities and pressure ratios
are examined in Section~5.} \\

\noindent The surface-brightness profiles extracted from the four sectors, together with the full-azimuth profile, are shown in Figure~\ref{fig:surf_brightness}. The full-azimuth profile was calculated from the total counts and exposure-area in each annulus and is therefore an exposure-area-weighted combination of the four sectors. We verified that the summed counts and exposure-areas of the four sectors reproduce the full-azimuth profile.\\

\noindent The NE profile remains close to the full-azimuth profile over most of the measured radial range, although the uncertainties increase in the outskirts. The NW profile is brighter than the full-azimuth profile over much of the radial range. The SE profile shows an excess at intermediate and large radii, consistent with the clumpy emission visible in this direction in the photon image. In contrast, the SW profile lies mostly below the full-azimuth profile outside the central region. These differences show that the X-ray emission is not azimuthally symmetric and contribute to the poor fit obtained with the single \(\beta\)-model.\\

\noindent The large-radius enhancement in the SE profile is associated with the clumpy X-ray emission southeast of the cluster centre. One of the eastern X-ray enhancements was previously identified as a possible infalling group by \citet{Iljenkarevic_2022}. Three galaxies detected in \hi with MeerKAT are projected near this X-ray enhancement.\\

\begin{table}
\centering
\caption{Properties of the three \hi candidates seen around the X-ray clump. {NED redshifts are external counterpart values, not the adopted \hi gas redshifts. The ID~52 value is from the 6dF catalogue entry listed by NED. The ID~26 entry cites the 2MASS Photometric Redshift catalogue; its individual measurement type and uncertainty are not established by the overview value.}}
\label{tab:three_gals}
\small
\setlength{\tabcolsep}{4pt}
\begin{tabular}{@{}rlccc@{}}
\hline
ID & Name & $\alpha$ (J2000) & $\delta$ (J2000) & NED $z$ \\
   &      & (h\,m\,s) & ($^\circ$\,$'$\,$''$) & \\
\hline
26 & ESO 207-G 024 & 07 10 29.0 & $-$49 12 23.5 & 0.04792 \\
50 & LEDA 479063   & 07 11 08.4 & $-$49 13 51.6 & --- \\
52 & LEDA 4683527  & 07 10 43.3 & $-$49 10 18.3 & {$0.03992 \pm 0.00015$} \\
\hline
\end{tabular}
\end{table}

\begin{figure*}
    \centering
    \hspace*{-.6cm}\includegraphics[scale=0.55]{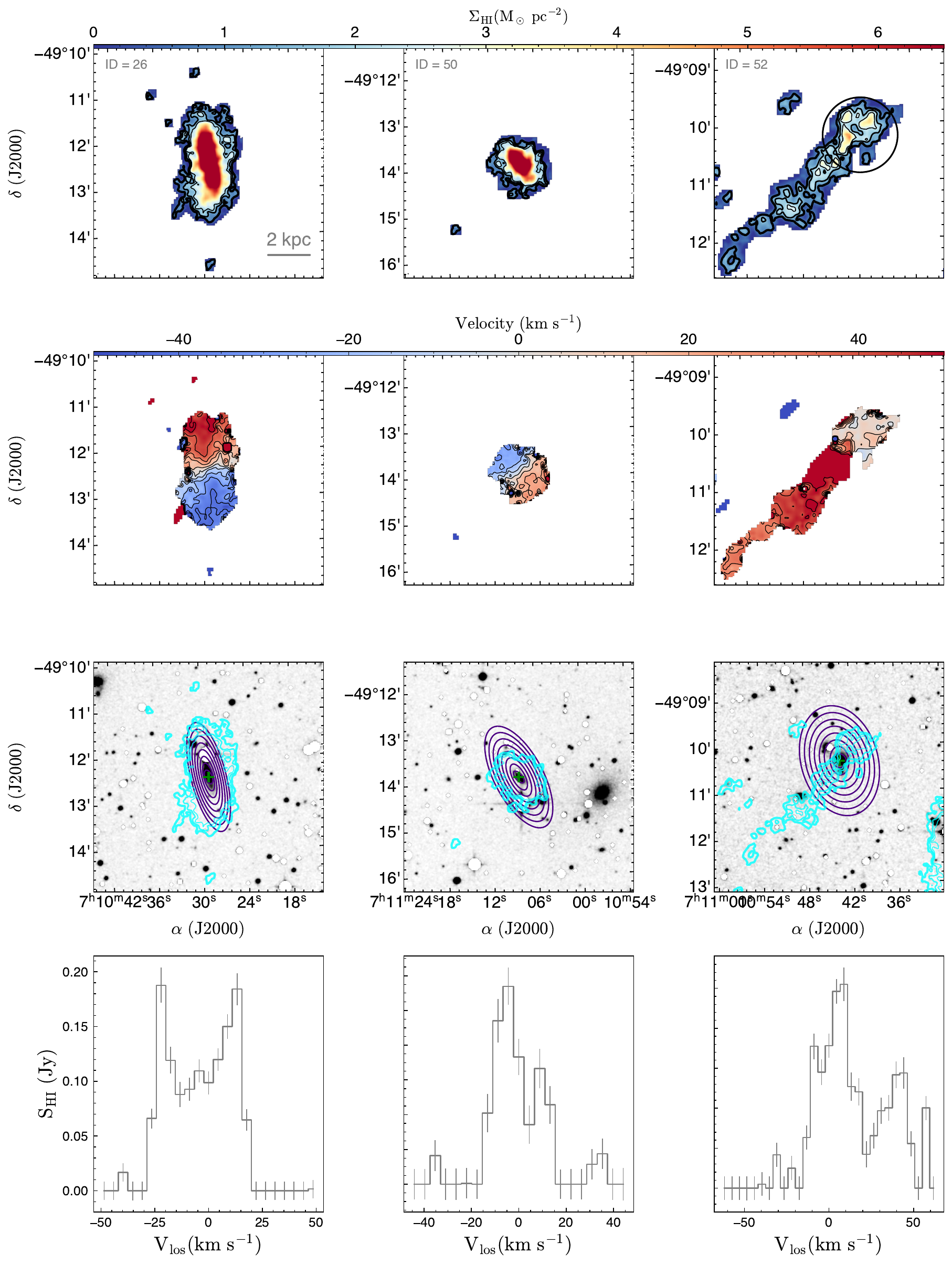}
    \caption{\textit{Top row}: MeerKAT \hi integrated-intensity maps of the three galaxies located near X-ray clump~1 (Figure~\ref{fig:surf_brightness}). The MeerKAT synthesized beam is shown in the lower-left corner of each panel, and the black ellipse marks the adopted main \hi disc of each galaxy. \textit{Second row}: \hi velocity fields. \textit{Third row}: DSS \textit{R}-band cutouts with the \hi moment-zero contours overlaid in cyan. White points indicate Gaia catalogue stars that were masked before extracting the optical profiles, while the green points mark the adopted optical centres. The indigo ellipses are isophotal fits to the DSS images used to extract the optical radial surface-brightness profiles and determine the stellar effective radii, \(R_{\rm eff}\). \textit{Bottom row}: Spatially integrated MeerKAT \hi spectra of the three galaxies.}
    \label{fig:clump_galaxies}
\end{figure*}

\noindent In Figure~\ref{fig:clump_galaxies}, we present the \hi intensity-weighted maps, velocity fields, and \hi spectra of the three galaxies (see Table~\ref{tab:three_gals}) located near the eastern X-ray clump. Notably, one of these, galaxy ID 52, has a prominent \hi tail that stretches the source to a total extent of $\sim$~190~kpc. The \hi spectrum of this galaxy displays an asymmetric single-horn profile, in contrast to the typical double-horn shape observed in regular rotating \hi discs. Its velocity field shows no clear signs of ordered rotation. In contrast, galaxy ID 26 has a regular \hi disc in its inner regions, with apparent signs of stripping in the outer \hi disc. For the third galaxy, located to the left of the clump, there is no evidence of disturbed \hi gas. The velocity fields of these latter two galaxies display regular rotation patterns, and their \hi spectra exhibit the classic double-horn profiles characteristic of undisturbed \hi discs, with only minimal asymmetries.

% \begin{table*}
% \centering
% \caption{Properties of the three \hi candidates seen around the X-ray clump. {NED redshifts are external counterpart values, not the adopted \hi gas redshifts. The ID~52 value is from the 6dF catalogue entry listed by NED. The ID~26 entry cites the 2MASS Photometric Redshift catalogue; its individual measurement type and uncertainty are not established by the overview value.}}
% \begin{tabular*}{\textwidth}{@{\extracolsep{\fill}}lllll}
% \hline
% ID & Name & $\rm \alpha$ (J2000) & $\rm \delta$ (J2000) & NED \textit{z} \\
% \hline
% 26 & ESO 207-G 024 & 07h10m29.0s & $-49^\circ12'23.5''$ & $z = 0.04792$ \\
% 50 & LEDA 479063 & 07h11m08.4s & $-49^\circ13'51.6''$ & --- \\
% 52 & LEDA 4683527 & 07h10m43.3s & $-49^\circ10'18.3''$ & {$z=0.039918\pm0.000150$} \\
% \hline
% \end{tabular*}
% \label{tab:three_gals}
% \end{table*}

\section{Spectral analysis}
\label{sec:spec_analysis}

To generate the modeling inputs for Abell~3408, we utilized the eSASS \texttt{srctool} task. This task extracts the raw counts for both the cluster and background while simultaneously computing the RMF and ARF calibration products necessary for spectral fitting. {The source spectrum was extracted within a circular aperture of radius 18.235~arcmin ($\simeq0.94$~Mpc), and the spectral background was extracted from a separate circular aperture of radius 6.029~arcmin, centred at $\alpha=07^{\rm h}10^{\rm m}39.3^{\rm s}$ and $\delta=-49^{\circ}42^{\prime}46.8^{\prime\prime}$ (J2000). Its centre is 38.17~arcmin from the adopted surface-brightness centre, at a position angle of $144.7^{\circ}$ east of north. It therefore lies in the south-eastern direction, rather than outside the SE sector. Its nearest edge is approximately 32.14~arcmin from that centre, beyond the adopted $R_{200}=29.05$~arcmin. The large and small black circles in the right panel of Figure~\ref{fig:tm0_corrected} identify the source and background apertures, respectively. The background aperture does not include the two clump positions marked in Figure~\ref{fig:surf_brightness}. This aperture is distinct from the 5~arcmin-radius imaging CXB region used in Section~\ref{sec:surf_brightness}.} \\

\noindent Spectral fitting is performed with \texttt{XSPEC} \citep{Arnaud_1996}. The X-ray emission from the cluster is modelled using an absorbed thermal plasma model: \texttt{TBabs~$\times$~apec}, where \texttt{TBabs} accounts for Galactic absorption \citep{Wilms_2000}. In the \texttt{apec} model, the redshift is fixed at \textit{z} = 0.0420, while the cluster temperature (\textit{k}\textsubscript{B}T), metallicity (\textit{Z}\textsubscript{$\odot$}), and normalization are left as free parameters. {In the adopted fit, the equivalent hydrogen column density is fixed at} $N_{\rm H}=3.58~\times~10^{20}$~cm$^{-2}$, based on the HI4PI survey \citep{hi4pi_2016}. \\

\begin{figure}
    \centering
    \includegraphics[width=\columnwidth]{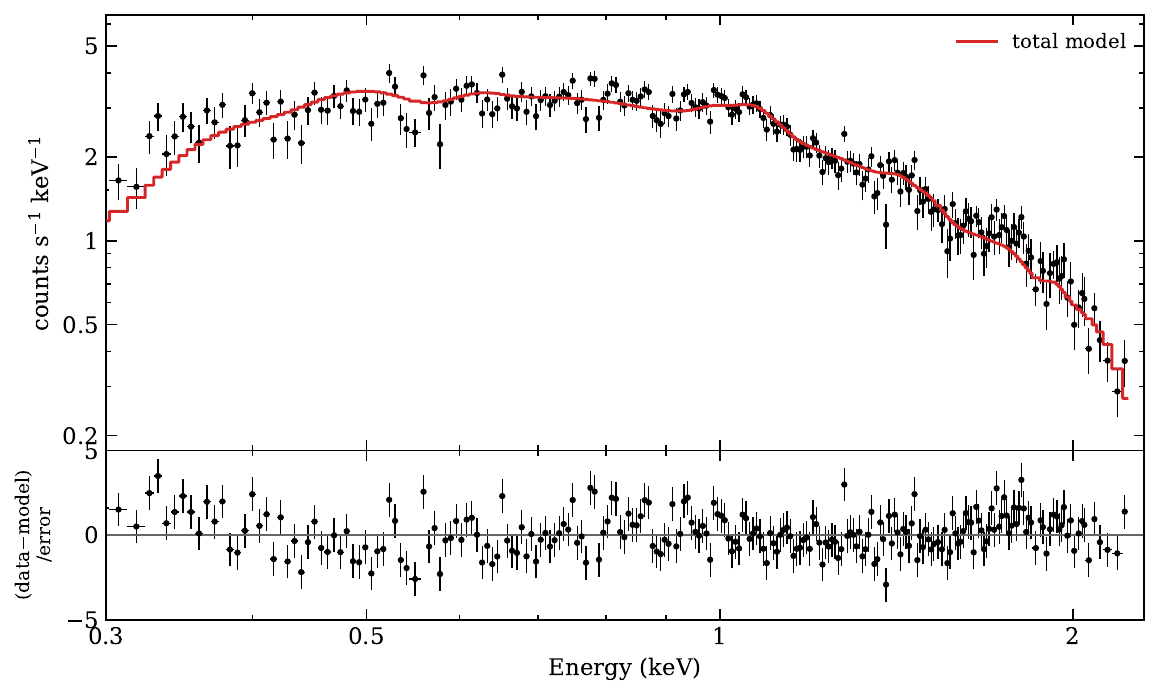}
    \caption{{TM0 source spectrum of Abell~3408 in the fitted 0.3~-~2.3~keV range. The upper panel shows the data with error bars in black and the exported total spectral model in red. The lower panel shows the exported residuals, $(\mathrm{data}-\mathrm{model})/\mathrm{error}$, with the horizontal line marking zero. The source-spectrum aperture has a radius of 18.235~arcmin.}}
    \label{fig:xray_spec}
\end{figure}

\noindent With $N_{\rm H}$ fixed, the fit yields \textit{k}\textsubscript{B}T~=~2.289~$\pm$~0.090~keV, $Z/Z_{\odot}$~=~0.188~$\pm$~0.022, and an \texttt{apec} normalization of (1.059~$\pm$~0.013)~$\times$~10$^{-2}$~cm$^{-5}$. The fit statistic is $C=397.89$ for 271 degrees of freedom, and the absorbed 0.3~-~2.3~keV luminosity is \textit{L}\textsubscript{X}~=~2.72~$\times$~10$^{43}$~erg\,s$^{-1}$. {The fixed-$N_{\rm H}$ fit supplies the normalization used in the subsequent density and pressure calculations. As a sensitivity check on the low-energy residuals and plasma parameters, we also perform a second fit with $N_{\rm H}$ free; this fit does not replace the adopted Galactic-column result.} This fit gives $N_{\rm H}=(2.272~\pm~0.251)~\times~10^{20}$~cm$^{-2}$, \textit{k}\textsubscript{B}T~=~2.723~$\pm$~0.142~keV, $Z/Z_{\odot}$~=~0.289~$\pm$~0.041, and an \texttt{apec} normalization of (0.976~$\pm$~0.018)~$\times$~10$^{-2}$~cm$^{-5}$. The fit statistic improves to $C=373.49$ for 270 degrees of freedom, and the corresponding absorbed 0.3~-~2.3~keV luminosity is \textit{L}\textsubscript{X}~=~2.75~$\times$~10$^{43}$~erg\,s$^{-1}$.\\

\noindent {The lower free-column value is not interpreted as an independent determination of Galactic foreground absorption below the HI4PI estimate. The improvement in the fit statistic alone does not identify the origin of the low-energy residuals. Freeing $N_{\rm H}$ raises the fitted temperature by approximately 19~per~cent and lowers the normalization by approximately 8~per~cent; the second fit therefore illustrates sensitivity to the absorption treatment rather than unchanged spectral parameters. The spectrum and fitted model are shown in Figure~\ref{fig:xray_spec}.}\\

\noindent The temperature obtained from the initial fit is consistent with the value reported by \citet{Iljenkarevic_2022} based on \textit{eROSITA} spectral analysis, who measured $k_{\mathrm{B}}T = 2.23~\pm~0.09$~keV for the Abell~3408 galaxy cluster. In contrast, the second fit yields a systematically higher temperature. The metallicity obtained with $N_{\rm H}$ fixed, $Z/Z_{\odot}~=~0.188\pm0.022$, is slightly lower than the value
$Z/Z_{\odot}~=~0.22^{+0.02}_{-0.01}$ reported by
\citet{Iljenkarevic_2022}, whereas the free-$N_{\rm H}$ fit gives a
higher metallicity of $Z/Z_{\odot}~=~0.289\pm0.041$.

% \begin{figure}
%     \centering
%     \hspace*{-.4cm}\includegraphics[scale=0.48]
%     {figures/corner.pdf}
%     \caption{The posterior distributions of the temperature (\textit{k}\textsubscript{B}T), metallicity (\textit{Z}\textsubscript{$\odot$}), and the normalization for the cluster \texttt{apec} model. The contour levels are shown in the legend.}
%     \label{fig:corner}
% \end{figure}

\section{Ram pressure stripping analysis}
\label{sec:ram_pressure}

We investigate whether the \hi galaxies seen around the X-ray clump (clump~1 in Figure \ref{fig:surf_brightness}) are undergoing ram-pressure stripping. According to the \cite{Gunn_Gott_1972} criterion, a galaxy experiences ram-pressure stripping when the ram pressure from the intra-cluster medium exceeds the gravitational restoring force of the galaxy's gas disc:

\begin{equation}
    \rho_{\rm ICM}(r)v^2_{\rm gal} > 2\pi G\Sigma_{*}\Sigma_{\rm HI},
\end{equation}

\noindent where $\rho_{\rm ICM}$(r) is the position-dependent density of the ICM at the galaxy's projected distance \textit{r} from the cluster centre, \textit{v}$_{\rm gal}$ is the velocity of the galaxy relative to the ICM, and $\Sigma_{*}$ and $\Sigma_{\rm HI}$ are the stellar and atomic-hydrogen surface mass densities, respectively. \\

\noindent To estimate the ram-pressure experienced by each galaxy, we account for the radial variation in ICM density using the fitted parameters of the single-$\beta$ model \citep{Cavaliere_1976} (see Section~\ref{sec:surf_brightness}). To get the ICM density at the location of the galaxy we start by calculating the three-dimensional electron density profile using:

\begin{equation}
    n_e(r) = n_0 \left[1 + \left(\frac{r}{r_c}\right)^2\right]^{-3\beta/2},
\end{equation}

\noindent where $\textit{n}_0$ is the central electron density and $r_c$ is the core radius.\\

\noindent We determine $n_0$ by matching the single-$\beta$ model to the normalization from the fixed-$N_{\rm H}$ XSPEC fit, $(1.059~\pm~0.013)~\times~10^{-2}$~cm$^{-5}$ (see Section~\ref{sec:spec_analysis}). The normalization of the thermal plasma model (\texttt{apec}) for the cluster component is given as:

\begin{equation}
    \mathrm{norm} = \frac{10^{-14}}{4\pi[D_{\rm A}(1 + z)]^2}\int n_{\rm e} n_{\rm H} \, dV,
\end{equation}

\noindent where \textit{D}$_{\rm A}$ is the angular-diameter distance to the source, and \textit{n}$_{\rm H}$~$\approx$~\textit{n}$_e$/1.2 is the hydrogen density. Substituting the adopted circular $\beta$-model {($\beta=0.4863$ and $r_c=2.712$~arcmin)} and {retaining the spherical volume integral inside an adopted normalization radius of 18.3~arcmin, which approximates the actual 18.235~arcmin source-spectrum aperture} ($\sim 945$~kpc), we obtain a central electron density of \textit{n}$_{0}$~=~1.70~$\times$~10$^{-3}$\,cm$^{-3}$. \\

\noindent {The spectral aperture is projected on the sky, whereas this conversion adopts a spherical integration volume. The resulting normalization and local densities are conditional on that geometry and on the single-$\beta$ description; they are not an independent deprojection of the gas around the SE clump. The corresponding ICM mass density is}

\begin{equation}
    \rho_{\rm ICM}(r) = \mu_e n_e(r) m_p,
    \label{eqn:density_cluster}
\end{equation}

\noindent where $\mu_{\rm e} = 1.17$ is the adopted mean molecular weight per electron and 
$m_{\rm p} = 1.6726 \times 10^{-24}~\text{g}$ is the proton mass.\\

\noindent {We use the directly measured \hi redshift of each galaxy to define its gas velocity relative to the adopted reference,
\begin{equation}
v_{\rm los}=c\,\frac{z_{\rm HI}-z_{\rm ref}}{1+z_{\rm ref}}.
\label{eq:relative_velocity}
\end{equation}
The 64 \hi detections have a mean redshift $z_{\rm ref}=0.04231$, a median of 0.04247 and a sample rest-frame velocity dispersion of approximately 690~km\,s$^{-1}$. We estimate the sampling uncertainty of the mean from 100,000 bootstrap resamples of 64 objects drawn with replacement. The bootstrap means have a 16th~-~84th percentile interval of 0.04202~-~0.04261 and a standard deviation of 0.00030, corresponding to approximately 86~km\,s$^{-1}$. We sample this distribution directly in the pressure calculation. This sampling error is distinct from the galaxy velocity dispersion and is conditional on the \hi-selected sample. The cosmological distance scale and spectral-normalization redshift remain fixed at $z=0.042$.} \\

\noindent {For ID~52, $z_{\rm HI}=0.039600$ and the NED counterpart value $z=0.039918\pm0.000150$ correspond to approximately $-780$ and $-688$~km\,s$^{-1}$ relative to this mean. Their difference is about 92~km\,s$^{-1}$, and the NED substitution lowers the nominal ram pressure by approximately 22~per~cent at fixed density. For ID~26, $z_{\rm HI}=0.040700$ and the NED value 0.047920 differ by about 2077~km\,s$^{-1}$ in this relative-velocity convention. Because the NED entry cites the 2MASS Photometric Redshift catalogue without providing an individual uncertainty in the overview, we do not treat it as an equally precise spectroscopic alternative. The \hi redshifts, rather than these external counterpart values, are used consistently for the pressure estimates.}\\

\noindent The gravitational restoring pressure ($P_{\rm grav} = 2\pi G\, \Sigma_{*}\Sigma_{\rm HI}$) is calculated from the \ion{H}{I} and optical data. To ensure that the two surface densities refer to the same physical region, we use the optical effective ellipse for each galaxy, with semi-major and semi-minor axes $a_{\rm eff}$ and $b_{\rm eff}$. Since $R_{\rm eff}$ encloses half of the optical light, we assume a spatially constant stellar mass-to-light ratio and take the enclosed stellar mass to be $0.5M_{*}$. We then calculate

\begin{equation}
\Sigma_{*}(<R_{\rm eff})
=
\frac{0.5M_{*}}{\pi a_{\rm eff}b_{\rm eff}},
\qquad
\Sigma_{\rm HI}(<R_{\rm eff})
=
\frac{M_{\rm HI}(<R_{\rm eff})}{\pi a_{\rm eff}b_{\rm eff}}.
\end{equation}

\noindent The \hi mass $M_{\rm HI}(<R_{\rm eff})$ is measured directly from the moment-zero map inside the same sky-projected ellipse. This matched-aperture calculation avoids combining a stellar surface density measured within $R_{\rm eff}$ with an \hi surface density averaged over a different disc radius. For ID~52, emission outside the optical effective ellipse, including the extended one-sided tail, is therefore excluded from the restoring-pressure estimate.\\

\noindent {These surface densities use the sky-projected aperture and are not corrected to face-on values. For a thin, coplanar stellar and gas disc at inclination $i$, $\Sigma_{\rm face}=\Sigma_{\rm proj}\cos i$, so correcting both components gives $P_{\rm grav,face}=P_{\rm grav,proj}\cos^2 i$ for otherwise fixed inputs. This correction would increase the pressure ratio. The disturbed and displaced \hi in ID~52 makes a single disc inclination uncertain; we therefore retain the projected calculation and identify this as a geometric limitation. Aperture-size scatter does not include this correction, and disc inclination is distinct from the unknown angle between the ICM flow and the disc.}\\

\noindent {We propagate the adopted uncertainties using 100,000 Monte Carlo realizations per galaxy. Each realization samples a joint $(\beta,r_c)$ draw and recalculates $n_0$ from the sampled fixed-$N_{\rm H}$ spectral normalization. The calculation includes its quoted measurement error and an additional assumed 3~per~cent lognormal normalization scatter, a 1~arcmin Gaussian radial term, and an assumed scatter of 0.10 in $\ln n_e$. We sample the member-mean bootstrap distribution and assume a 10~km\,s$^{-1}$ \hi velocity error. For the restoring pressure, the adopted scales are 0.10~dex in stellar mass, 10~per~cent in the \hi mass scale, and a lognormal aperture-scale scatter $\sigma_{\ln R}=0.20$ at fixed axis ratio, with enclosed \hi mass remeasured as the aperture varies. These are conditional uncertainty prescriptions, not all independently measured errors. We retain the established matched-aperture restoring-pressure draws when updating the density-model samples. Medians and 16th~-~84th percentiles are quoted in Table~\ref{tab:rps_galaxies}; the median ratio is calculated from the ratio draws and need not equal the ratio of the two pressure medians.}\\

\begin{table}
\centering
\caption{Properties and {conditional projected pressure estimates for the two \hi detections with available stellar masses. Pressures and ratios are Monte Carlo medians with central 68~per~cent intervals; surface densities use the same adopted projected optical effective ellipse without an inclination correction. The listed \hi masses are total masses, whereas $P_{\rm grav}$ uses the enclosed masses. The intervals do not include a calibrated uncertainty for all local ICM structure or three-dimensional geometry.}}
\label{tab:rps_galaxies}
\setlength{\tabcolsep}{3pt}
\renewcommand{\arraystretch}{1.2}
\small
\begin{tabular*}{\columnwidth}{@{\extracolsep{\fill}}lcc}
\hline
Property & ID~26 & ID~52 \\
\hline
Name & ESO~207-G~024 & LEDA~4683527 \\
$z_{\rm HI}$ & 0.0407 & 0.0396 \\
$\log(M_{\rm HI}/M_{\odot})$ & 10.40 & 10.03 \\
$\log(M_{*}/M_{\odot})$ & 11.70 & 11.16 \\
$P_{\rm ram}$ & {$4.00^{+1.78}_{-1.38}\times10^{-13}$} & {$9.42^{+2.58}_{-2.15}\times10^{-13}$} \\
$P_{\rm grav}$ & {$2.19^{+1.98}_{-1.07}\times10^{-11}$} & {$3.58^{+3.12}_{-1.72}\times10^{-13}$} \\
$P_{\rm ram}/P_{\rm grav}$ & {$0.0180^{+0.0209}_{-0.0096}$} & {$2.61^{+2.67}_{-1.28}$} \\
\hline
\end{tabular*}
\par\smallskip
{\footnotesize Pressure units are dyn\,cm$^{-2}$.}
\end{table}

\noindent The measured properties and projected ram-pressure estimates for IDs~26 and~52 are summarized in Table~\ref{tab:rps_galaxies}. We restrict the analysis to these two galaxies because ID~50 does not have a reliable stellar-mass estimate, preventing calculation of its gravitational restoring pressure.\\

\noindent {For ID~52, the adopted calculation gives $Q=P_{\rm ram}/P_{\rm grav}=2.61\,[1.33, 5.28]$, whereas ID~26 gives $Q=0.0180\,[0.0084,0.0389]$. Under these assumptions, ID~52 is susceptible to stripping according to the projected pressure comparison, while ID~26 remains below unity. The one-sided $\sim190$~kpc \hi tail and disturbed gas morphology of ID~52 provide additional motivation for a ram-pressure interpretation; a pressure ratio above unity alone does not identify the cause of the disturbance.} \\

\noindent {As a separate shape test, substituting the elliptical-profile parameters into the same spherical-equivalent density prescription lowers the median density by approximately 11~per~cent at ID~26 and 13~per~cent at ID~52; the latter gives $Q=2.27\,[1.16,4.60]$. The circular extra-scatter fit gives $Q=2.62\,[1.33,5.31]$ for ID~52. These are sensitivity results, not a calibrated systematic confidence interval. In particular, the assumed 0.10 scatter in $\ln n_e$ is not a measurement of the density enhancement in the SE clump.} \\

\noindent {The relevant gas may also move relative to the galaxy-based reference, particularly if the clump belongs to an infalling group. Illustrative shifts of the assumed local gas reference velocity by $-300$ and $+300$~km\,s$^{-1}$ give median ID~52 ratios of approximately 0.98 and 5.04 in the separate velocity-sensitivity calculation. These shifts are model choices, not confidence limits or measurements of group motion. The galaxy bootstrap does not constrain this local gas velocity, and the smooth density model does not determine the density of a possible group.}\\

\noindent Both galaxies are evaluated beyond the {18.3~arcmin radius adopted for the spherical density normalization.} The local densities therefore require a modest extrapolation of the fitted single-$\beta$ model. Moreover, the asymmetric ICM morphology means that the azimuthally averaged model is only an approximate description of the gas surrounding the individual galaxies.\\

\noindent The ram-pressure estimates are affected by projection effects because only the projected clustercentric distance and line-of-sight velocity of each galaxy are known. The true three-dimensional clustercentric distance satisfies \(r_{\rm 3D}\geq R_{\rm proj}\). Therefore, evaluating the ICM density at \(R_{\rm proj}\) gives the maximum density expected at the galaxy's position, since the density decreases with increasing clustercentric radius. Conversely, the measured line-of-sight velocity is only one component of the galaxy's total velocity, such that \(v_{\rm 3D}\geq |v_{\rm los}|\). The true ram pressure can therefore be written as
\[
P_{\rm ram,true}=\rho_{\rm ICM}(r_{\rm 3D})v_{\rm 3D}^{2},
\]
whereas our estimate uses \(\rho_{\rm ICM}(R_{\rm proj})v_{\rm los}^{2}\). The distance and velocity projection effects act in opposite directions: deprojecting the distance reduces the estimated ICM density, while deprojecting the velocity increases the estimated ram pressure. Consequently, the net correction cannot be determined without information about the three-dimensional positions and velocities of the galaxies. The ram-pressure values presented here should therefore be regarded as projected estimates. {The disturbed \hi morphology and extended one-sided tail of ID~52 are consistent with ram pressure acting on its gas, but they do not remove these geometric limitations.}\\

% These results demonstrate the importance of using position-dependent ICM densities when assessing ram-pressure stripping, as the variation in local conditions significantly affects the calculated ram-pressures. The Î²\beta
% Î²-model approach allows us to properly account for the declining ICM density with radius, providing more physically accurate estimates than assuming a uniform density throughout the cluster.

\noindent {Tidal interactions and processing in a group remain possible explanations or contributing mechanisms. An asymmetric single-horn spectrum and a one-sided \hi tail do not uniquely identify ram-pressure stripping. The extended gas morphology, projected association with an X-ray clump and conditional pressure comparison motivate ram pressure as a plausible contributor, but do not establish that it acted alone. A group environment could affect both the interaction history and the local ICM velocity and density. The present analysis therefore does not exclude tides or preprocessing, and does not infer a stripped-gas fraction or stripping history from the pressure criterion.}\\

\section{Summary and Conclusions}
\label{sec:conclusions}

In this paper, we have combined MeerKAT \hi spectral-line
observations with \textit{eROSITA} X-ray
performance-verification observations of Abell~3408.
We have investigated the morphology and properties of the hot
intra-cluster medium (ICM) and its potential influence on
individual cluster galaxies. The main findings are summarised
as follows:

\begin{itemize}

\item We have carried out a qualitative analysis of the
\textit{eROSITA} images and identified an elongation of the
central X-ray emission towards the neighbouring cluster
Abell~3407, which lies to the north-west at a projected
distance of approximately 1.7~Mpc.\\

\item We have studied the ICM morphology by extracting
surface-brightness profiles from four position-angle sectors:
NE ($0$~-~$90^{\circ}$), SE ($90$~-~$180^{\circ}$),
SW ($180$~-~$270^{\circ}$), and NW ($270$~-~$360^{\circ}$).
The SE profile shows a broad excess at intermediate and large
radii, corresponding to the clumpy X-ray emission visible in
this direction. We have also repeated the extraction using
elliptical annuli. Directional differences remain visible,
although this comparison does not establish unchanged
statistical significance for individual enhancements.
Neither geometry yields an adequate single-$\beta$ description
of the complete profile.\\

\item We have identified three of the 64 MeerKAT
\hi-detected galaxies near the eastern X-ray clump, with no
\hi detections immediately associated with the other clump.
One of these galaxies, ID~52, exhibits an elongated \hi tail
and a disturbed gas distribution. Its velocity field shows
no clear signs of regular rotation, and its integrated
\hi spectrum has an asymmetric single-horn profile.\\

\item We have performed spectral analysis using a circular
source aperture of radius 18.235~arcmin
($\simeq0.94$~Mpc), fitting an absorbed thermal-emission
model over 0.3~-~2.3~keV. With $N_{\rm H}$ fixed to the
adopted Galactic value, we have obtained
$k_{\rm B}T=2.289\pm0.090$~keV,
$Z/Z_{\odot}=0.188\pm0.022$, and an \texttt{apec}
normalization of $(1.059\pm0.013)\times10^{-2}$~cm$^{-5}$.
As a separate sensitivity test, we have repeated the fit
with $N_{\rm H}$ free, obtaining
$N_{\rm H}=(2.272\pm0.251)\times10^{20}$~cm$^{-2}$,
$k_{\rm B}T=2.723\pm0.142$~keV,
$Z/Z_{\odot}=0.289\pm0.041$, and a normalization of
$(0.976\pm0.018)\times10^{-2}$~cm$^{-5}$.
The corresponding absorbed 0.3~-~2.3~keV luminosities are
$L_{\rm X}=2.72\times10^{43}$ and
$2.75\times10^{43}$~erg\,s$^{-1}$, respectively.
The fixed-column fit supplies the normalization used in the
density and pressure calculations.\\

\item We have assessed the plausibility of ram-pressure
stripping using stellar and \hi surface densities measured
within the same adopted projected optical effective ellipse.
We have obtained
$P_{\rm ram}/P_{\rm grav}=2.61\,[1.33,5.28]$ for ID~52
and $0.0180\,[0.0084,0.0389]$ for ID~26, where brackets
denote conditional central 68~per~cent intervals.
The ID~52 result, together with its extended \hi morphology
and prominent X-ray counterpart, supports the plausibility
of ram-pressure stripping under the adopted density,
velocity and aperture assumptions. Tidal interactions and
group processing remain possible contributors.\\

\end{itemize}

\noindent This work has demonstrated the value of combining
spatially resolved \hi and X-ray observations to investigate
the relationship between ICM structure and gas removal in
individual galaxies. With the sensitivity and spatial
resolution of forthcoming SKAO surveys, this approach could
be extended to larger cluster samples, enabling statistical
investigations of how cluster assembly, mergers and local
ICM substructure influence ram-pressure stripping and
galaxy evolution.

\section*{Acknowledgements}

We thank the anonymous referee for their useful and in-depth
comments that have greatly improved the quality of this manuscript. We would like to thank the staff of the South African Radio Astronomy Observatory (SARAO\footnote{www.sarao.ac.za}) who made these observations possible. We acknowledge support from the Southern African Large Telescope (SALT)-Stobie Scholarships and Visits programme funded by the National Research Foundation and Rutgers, The State University of New Jersey. XN and RPD acknowledge funding from the South African Radio Astronomy Observatory (SARAO), which is a facility of the National Research Foundation (NRF), an agency of the Department of Science, Technology and Innovation (DSTI). RPD's research is funded by the South African Research Chairs Initiative of the DSI/NRF.
The MeerKAT telescope is operated by the South African Radio Astronomy Observatory (SARAO), which is a facility of the National Research Foundation, an agency of the Department of Science, Technology and Innovation. The authors also acknowledge the use of the ilifu cloud computing facility - \href{https://www.ilifu.ac.za/}{www.ilifu.ac.za}, a partnership between the University of Cape Town, the University of the Western Cape, the
University of Stellenbosch, Sol Plaatje University, the Cape
Peninsula University of Technology and the South African
Radio Astronomy Observatory. The Ilifu facility is supported
by contributions from the Inter-University Institute for Data
Intensive Astronomy (IDIA - a partnership between the University of Cape Town, the University of Pretoria, the University of the Western Cape and the South African Radio Astronomy Observatory), the Computational Biology division at UCT, and the Data Intensive Research Initiative of South
Africa (DIRISA). This work has made use of the Cube Analysis and Rendering Tool for Astronomy \citep[CARTA,][]{Comrie_2021}. This research made use of Astropy\footnote{http://www.astropy.org}, a community-developed core Python package for Astronomy. This research makes use of the semi-automated MeerKAT data calibration pipeline, \textsc{Oxkat}\footnote{https://github.com/IanHeywood/oxkat}. \\

\section*{Data Availability}

The MeerKAT data used in this work can be made available upon reasonable request. The \textit{eROSITA} observations are publicly available.


\bibliographystyle{mnras}
\bibliography{example} %

%%%%%%%%%%%%%%%%%%%%%%%%%%%%%%%%%%%%%%%%%%%%%%%%%%

%%%%%%%%%%%%%%%%% APPENDICES %%%%%%%%%%%%%%%%%%%%%

\appendix

\bsp	% typesetting comment
\label{lastpage}
\end{document}